\newif\ifapslayout
\IfFileExists{revtex4-2.cls}{\apslayouttrue}{\apslayoutfalse}
\ifapslayout
  \documentclass[
    aps,
    prl,
    reprint,
    preprintnumbers,
    superscriptaddress,
    amsmath,
    amssymb,
    nofootinbib,
    floatfix,
    longbibliography
   ]{revtex4-2}
\else
  \documentclass[10pt,letterpaper,twocolumn]{article}
  \usepackage[top=16mm,bottom=16mm,left=15mm,right=15mm,columnsep=6mm]{geometry}
  \usepackage{mathptmx}
  \usepackage[numbers,sort&compress]{natbib}
  \usepackage{flushend}

\fi
\ifapslayout\usepackage{mathptmx}\fi
\usepackage{amsmath,amssymb}
\usepackage{microtype}
\usepackage{xcolor}
\usepackage{tikz}
\definecolor{miInk}{RGB}{22,41,58}
\definecolor{miRule}{RGB}{185,196,207}
\definecolor{miGray}{RGB}{91,104,119}
\definecolor{miPrefix}{RGB}{30,85,154}
\definecolor{miExtra}{RGB}{174,69,13}
\definecolor{miWindow}{RGB}{0,109,101}
\ifapslayout\else
  \usepackage[font=small,labelfont=bf,labelsep=period,skip=5pt]{caption}
  
\fi
\usepackage{hyperref}
\definecolor{linkblue}{RGB}{21,64,126}
\hypersetup{colorlinks=true,linkcolor=linkblue,citecolor=linkblue,urlcolor=linkblue,
  pdftitle={Locality-Redundancy Trade-Offs in Encoding (1+1)-Dimensional SU(N) Lattice Gauge Theories},
  pdfauthor={Tianyin Li}}
\newcommand{\SUN}{\mathrm{SU}(N)}
\newcommand{\Fock}{\mathcal F}
\newcommand{\Hphys}{\mathcal H_{\mathrm{phys}}}
\newcommand{\Hout}{\mathcal H_{\mathrm{out}}}
\newcommand{\Hzero}{\mathcal H_0}
\newcommand{\Kreg}{\mathcal K}
\newcommand{\SymRep}{\mathrm{Sym}}
\newcommand{\idop}{\mathbf 1}
\newcommand{\traceop}{\operatorname{Tr}}
\newcommand{\covar}{\operatorname{Cov}}
\newcommand{\vari}{\operatorname{Var}}
\newcommand{\EE}{\mathbb E}
\newcommand{\enorm}[1]{\lVert #1\rVert}
\providecommand{\ket}[1]{\lvert#1\rangle}
\newcommand{\topic}[1]{\par\emph{#1.}---}
\newcommand{\lettertitle}{Locality--Redundancy Trade-Offs in Encoding $(1+1)$-Dimensional $\mathrm{SU}(N)$ Lattice Gauge Theories}
\newcommand{\letteraddress}{RIKEN Center for Interdisciplinary Theoretical and Mathematical Sciences (iTHEMS), RIKEN, Wako 351-0198, Japan}
\newcommand{\letterabstract}{%
Simulating lattice gauge theories poses a trade-off between eliminating unphysical states and preserving locality. For open $(1+1)$-dimensional $\SUN$ lattice gauge theories with staggered fermions on $L$ sites, we prove that every redundancy-free encoding with bounded register dimensions requires an interaction radius of $\Omega(\log L)$ for the full Hamiltonian. Reading out the electric Casimir at each link requires a radius of $\Omega(L)$. Both obstructions persist even when the full outgoing color multiplet is retained, in which case the physical Hilbert space factorizes exactly over sites. Introducing $\Theta(\log L)$ ancillary qubits per lattice site suffices to reduce the Casimir readout radius to a constant. More generally, we construct a periodic encoding that explicitly quantifies the trade-off between the Casimir readout radius and the required storage overhead.}

\begin{document}\lefthyphenmin=2\relax\righthyphenmin=3\relax
\ifapslayout\else
  \lefthyphenmin=2\relax
  \righthyphenmin=3\relax
  \raggedbottom
  \setlength{\abovedisplayskip}{7.5pt plus 2pt minus 2pt}
  \setlength{\belowdisplayskip}{7.5pt plus 2pt minus 2pt}
  \setlength{\textfloatsep}{13pt plus 2pt minus 2pt}
\fi
\ifapslayout
  \preprint{RIKEN-iTHEMS-Report-26}

  \title{\texorpdfstring{\lettertitle}{Locality-Redundancy Trade-Offs in Encoding (1+1)-Dimensional SU(N) Lattice Gauge Theories}}

  \author{Tianyin Li}
  \affiliation{\letteraddress}

  \date{\today}
  \begin{abstract}
    \letterabstract
  \end{abstract}
  \maketitle
\else
  \twocolumn[%
    \begin{minipage}{\textwidth}
    \centering
    {\Large\bfseries\lettertitle\par}
    \vspace{7pt}
    {\normalsize Tianyin Li\par}
    \vspace{2pt}
    {\small\itshape\letteraddress\par}
    \vspace{3pt}
    {\small (Dated \today)\par}
    \vspace{7pt}
    \begin{minipage}{0.84\textwidth}
      \small\letterabstract
    \end{minipage}\par
    \vspace{13pt}
    \end{minipage}]
\fi

\noindent\emph{Introduction.}---Quantum many-body systems with local non-Abelian $\SUN$ gauge symmetries play a central role in many areas of modern physics. In high-energy physics, $\mathrm{SU}(3)$ lattice gauge theory (LGT) provides a nonperturbative framework for studying quantum chromodynamics (QCD)~\cite{Brambilla:2014jmp}, including confinement~\cite{Bali:2000gf,Greensite:2003bk}, chiral symmetry breaking~\cite{Creutz:2000bs,Faber:2017alm}, and hadron structure~\cite{Hagler:2009ni,Cichy:2018mum,Ji:2020ect}. Real-time processes such as hadronization pose additional challenges~\cite{Andersson:1983ia,Albino:2008gy,Metz:2016swz}. In condensed-matter physics, related local constraints and emergent gauge structures arise in quantum spin liquids~\cite{Wen:2002zz,Savary:2016ksw,Broholm:2020alk}, parton descriptions of strongly correlated electrons~\cite{Lee:1992zz,Lee:2006zzc}, and studies of disorder-free localization~\cite{Smith:2017cpa,Karpov:2020nhy,Cataldi:2025rue}. Quantum link models~\cite{Chandrasekharan:1996ih,Wiese:2021djl} offer a route to realizing gauge theories with ultracold atoms~\cite{Zohar:2015hwa,Halimeh:2023lid}.

Quantum computing~\cite{Lamm:2019bik,Klco:2021lap,Bauer:2022hpo} and tensor networks~\cite{Banuls:2019rao,Banuls:2019bmf} have emerged as powerful nonperturbative tools for studying Hamiltonian LGTs, even in regimes where Monte Carlo methods face a sign problem. In lower-dimensional models, applications range from bound-state spectroscopy~\cite{Banuls:2017ena,Atas:2021ext,Itou:2023img} and finite-density matter~\cite{Yamamoto:2021vxp,Hayata:2023pkw,Hidaka:2024zkd,Fujikura:2026tqk} to pair production~\cite{Martinez:2016yna}, string breaking~\cite{Kuhn:2015zqa,Gupta:2026tcg}, and hadron scattering~\cite{Belyansky:2023rgh,Chai:2025qhf,Davoudi:2025rdv,Barata:2025rjb}. Related work addresses the extraction of scattering amplitudes~\cite{Briceno:2020rar,Li:2023kex,Burbano:2025pef}, parton distributions~\cite{Lamm:2019uyc,Li:2021kcs,Banuls:2025wiq,Kang:2025xpz,Grieninger:2025mbm,Grieninger:2026war,Li:2026thq}, and hadronic tensors~\cite{Ikeda:2025bjb,Zou:2026cfk}. Real-time simulations also probe jet dynamics~\cite{Florio:2023dke,Janik:2025bbz} and hadronization~\cite{Li:2022lyt,Florio:2024aix,Li:2024nod}. For gauge theories, the choice of encoding is particularly important because the full Hilbert space contains unphysical states. Two standard strategies address this redundancy. One retains the enlarged Hilbert space and enforces Gauss's law, keeping both the Hamiltonian density and the electric energy density local~\cite{Raychowdhury:2019iki,Kadam:2022ipf}. This simplifies time evolution and electric energy measurements at the expense of extra qubits or larger local Hilbert spaces. The resource cost depends on the lattice discretization~\cite{Carena:2022kpg} and the link encoding~\cite{Lamm:2024jnl}. The other strategy eliminates redundant degrees of freedom by fixing a gauge (such as axial gauge) and solving Gauss's law explicitly~\cite{Sala:2018dui,Davoudi:2020yln,Farrell:2022wyt}. This saves qubits but can make both the Hamiltonian and the electric energy densities nonlocal. \emph{Can a gauge choice or encoding preserve spatial locality while eliminating all unphysical states?} Even in $(1+1)$ dimensions, gauge fixing alone leaves this question open. With the full outgoing color multiplet retained, the physical Hilbert space already factorizes into an exact tensor product. Arguments based on the nonfactorization of gauge-theory Hilbert spaces across spatial cuts~\cite{Donnelly:2011hn,Casini:2013rba,Donnelly:2014gva,Harlow:2015lma,Donnelly:2016auv} therefore do not settle the question.

We answer this question for open $(1+1)$-dimensional $\SUN$ Kogut--Susskind LGTs~\cite{Kogut:1974ag} with staggered fermions. Related work addresses algebraic locality under symmetry constraints~\cite{Harlow:2025cqc} and canonical dual formulations in higher dimensions~\cite{Garofalo:2026pwd}. For both fixed color-neutral boundaries and free outgoing color, we allow \emph{any} unitary encoding onto a tensor product of spatially labeled registers. (i) With bounded register dimensions, the full Hamiltonian requires an interaction radius $r_H=\Omega(\log L)$. (ii) Reading out the electric Casimirs $C_n=\sum_a(E_n^a)^2$ requires $r_C=\Omega(L)$ even if register dimensions grow with $L$. (iii) With redundancy, fixed-radius readout costs $\Theta(L\log L)$ extra qubits. Our periodic encoding attains this cost. For $\mathrm{SU}(2)$, loop-string-hadron registers storing all accessible fluxes achieve the same scaling~\cite{Raychowdhury:2019iki,Raychowdhury:2018osk,Davoudi:2022xmb}. Our proofs use spectral invariants~\cite{Cotler:2017abq} and correlations in the maximally mixed physical state.

\topic{Nonlocality of the Hamiltonian in the physical subspace}
In $(1+1)$ dimensions, the Kogut--Susskind Hamiltonian of an $\SUN$ LGT in axial gauge, $A_1^a=0$, is given in lattice units by
\begin{align}
 H={}&-\frac{i}{2}\sum_{n=1}^{L-1}
  \left(\phi_n^\dagger\phi_{n+1}-\phi_{n+1}^\dagger\phi_n\right)
  +m\sum_{n=1}^{L}(-1)^n\phi_n^\dagger\phi_n \nonumber\\
 &+\frac{g^2}{2}\sum_{n=1}^{L-1}\sum_{a=1}^{N^2-1}
   \left(\sum_{\ell=1}^{n}Q_\ell^a\right)^2
 \equiv H_K+H_m+H_E ,
 \label{eq:axham}
\end{align}
where $m$ and $g$ are the bare fermion mass and gauge coupling. We keep $N\ge2$, $m$, and $g\ne0$ fixed as $L$ grows. The sums in $H_K$ and $H_E$ run over the $L-1$ interior links of the open chain. Each link has the untruncated Hilbert space $L^2(\SUN)$ before we solve Gauss's law.

The fermion field $\phi_n$ has $N$ color components in the fundamental representation $F$. The onsite Fock space $\Fock=\bigoplus_{\nu=0}^N\Lambda^\nu F$ has dimension $d=2^N$, with $\nu$ the occupation. The color charges are $Q_n^a=\phi_n^\dagger T^a\phi_n$, with $\traceop_F(T^aT^b)=\delta^{ab}/2$.

With zero incoming flux $E_0^a=0$, Gauss's law gives $C_n=\sum_a(E_n^a)^2=\sum_a(\sum_{\ell=1}^nQ_\ell^a)^2$ on link $(n,n+1)$, with electric energy $(g^2/2)C_n$. At each site the incoming representation couples to the onsite matter~\cite{Baez:1994hx,Burgio:1999tg}. Iterating these couplings gives $\Hout\simeq\Fock^{\otimes L}$ when the full outgoing color multiplet is retained. Fixing both exterior fluxes to zero selects $\Hzero\simeq\operatorname{Inv}_{\SUN}\Fock^{\otimes L}$.

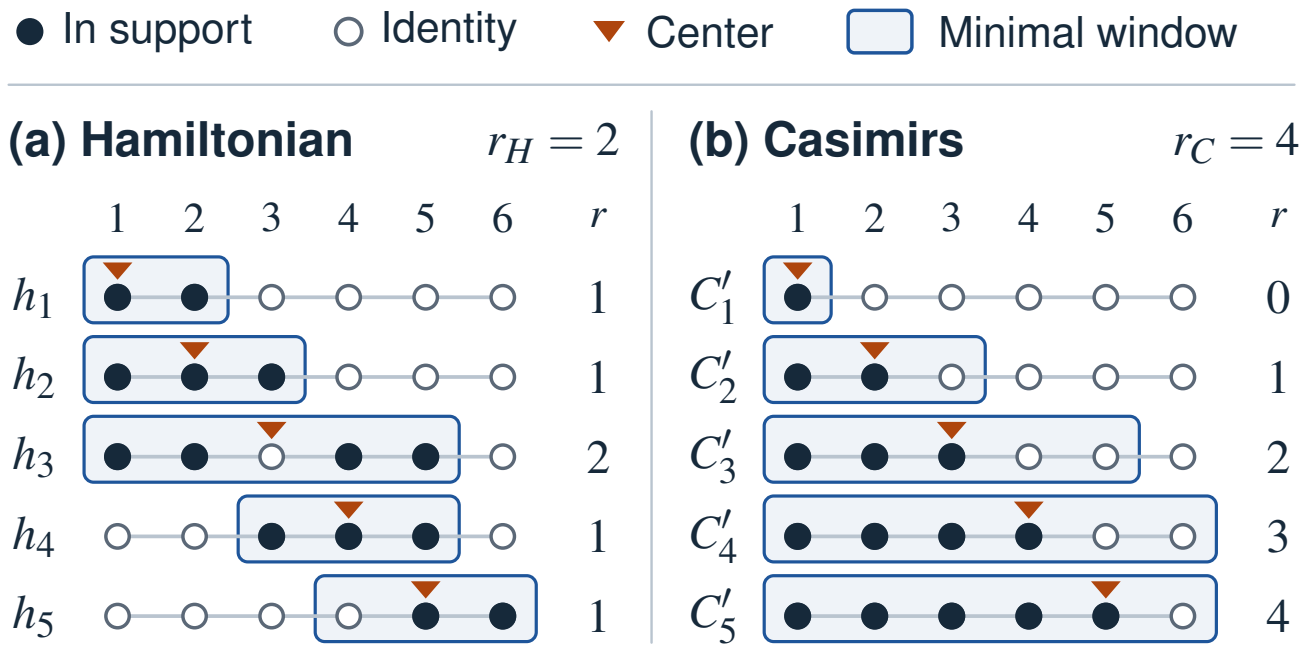
\begin{figure}[t]
\centering
\begin{tikzpicture}[x=1pt,y=-1pt,inner sep=0pt,outer sep=0pt,
 line cap=round,line join=round,
 every node/.style={font=\fontfamily{phv}\fontsize{8}{9}\selectfont,text=miInk},
 fh/.style={font=\fontfamily{phv}\bfseries\fontsize{9}{10}\selectfont},
 fm/.style={font=\fontsize{9}{10}\selectfont}]
\path[use as bounding box] (0,0) rectangle (244,122);
\fill[miInk] (5,6) circle (2.55pt);
\node[anchor=west] at (11,6) {In support};
\draw[miGray,fill=white,line width=.7pt] (65,6) circle (2.45pt);
\node[anchor=west] at (71,6) {Identity};
\fill[miExtra] (111,4)--(117,4)--(114,8)--cycle;
\node[anchor=west] at (121,6) {Center};
\draw[miPrefix,fill=miPrefix!7,rounded corners=1.2pt,line width=.65pt]
 (159,2) rectangle (171,10);
\node[anchor=west] at (176,6) {Minimal window};
\draw[miRule,line width=.45pt] (1,16)--(243,16);
\node[fh,anchor=west] at (1,27) {(a) Hamiltonian};
\node[fm,anchor=east] at (116,27) {$r_H=2$};
\node[fh,anchor=west] at (129,27) {(b) Casimirs};
\node[fm,anchor=east] at (244,27) {$r_C=4$};
\draw[miRule,line width=.45pt] (122,21)--(122,121);
\foreach \off in {0,128}{
 \foreach \i in {1,...,6} \node at (\off+7+14.5*\i,41) {$\i$};
 \node at (\off+112,41) {$r$};
}
\foreach \off/\lab/\yy/\ctr/\rad/\sites in {
 0/h_1/56/1/1/{1,2},0/h_2/71/2/1/{1,2,3},0/h_3/86/3/2/{1,2,4,5},
 0/h_4/101/4/1/{3,4,5},0/h_5/116/5/1/{5,6},
 128/C'_1/56/1/0/{1},128/C'_2/71/2/1/{1,2},128/C'_3/86/3/2/{1,2,3},
 128/C'_4/101/4/3/{1,2,3,4},128/C'_5/116/5/4/{1,2,3,4,5}}{
 \pgfmathsetmacro{\lo}{\off+7+14.5*max(1,\ctr-\rad)-6.3}
 \pgfmathsetmacro{\hi}{\off+7+14.5*min(6,\ctr+\rad)+6.3}
 \pgfmathsetmacro{\xx}{\off+7+14.5*\ctr}
 \filldraw[miPrefix,fill=miPrefix!7,rounded corners=1.8pt,line width=.6pt]
    (\lo,\yy-7.6) rectangle (\hi,\yy+4.8);
 \draw[miRule,line width=.7pt] (\off+21.5,\yy)--(\off+94,\yy);
 \foreach \i in {1,...,6}
  \draw[miGray,fill=white,line width=.65pt] (\off+7+14.5*\i,\yy) circle (2.2pt);
 \foreach \i in \sites \fill[miInk] (\off+7+14.5*\i,\yy) circle (2.55pt);
 \fill[miExtra] (\xx-2.8,\yy-6.55)--(\xx+2.8,\yy-6.55)--(\xx,\yy-3.3)--cycle;
 \node[fm] at (\off+6,\yy) {$\lab$};
 \node[fm] at (\off+112,\yy) {$\rad$};
}
\end{tikzpicture}
\caption{Six sites in axial gauge with free outgoing color. (a) Put charge pairs $(1,4),(1,5),(2,4),(2,5)$ in $h_3$. All other terms fit within radius one ($h_6=0$). To see why $r_H=2$ is optimal, set $X=\sum_a Q_1^aQ_5^a$. Any radius-one term $h$ misses site 1 or 5, so $\traceop(Xh)=0$ by tracelessness. By linearity, $\traceop(XH)=g^2\traceop(X^2)>0$ rules out every radius-one decomposition. (b) Each $C'_n$ acts on sites 1 through $n$. Centering at $n$ gives $r_C=\max_n(n-1)=4$.}
\label{fig:locality}
\end{figure}

For free outgoing color, $C_{L-1}$ contains $2\sum_a Q_1^a Q_{L-1}^a$, coupling sites $L-2$ lattice spacings apart. This illustrates nonlocality in axial gauge. To compare encodings, we define locality for Hamiltonian interactions and Casimir readouts.

Let $\Hphys$ be either physical space of dimension $D$. Consider any unitary $W$ from $\Hphys$ onto $\Kreg=\bigotimes_{i=1}^L\Kreg_i$, where $d_i=\dim\Kreg_i$ and $\prod_i d_i=D$. Each site can store information from anywhere on the chain. The support $\operatorname{supp}O$ is the smallest set outside which $O$ acts as the identity. For example, the Pauli string $O=Z_1 Z_9 Z_{12}$ on a qubit chain has $\operatorname{supp}O=\{1,9,12\}$.

For $x\in\Lambda=\{1,\ldots,L\}$, define the window $B_r(x)=\{i\in\Lambda:|i-x|\le r\}$. For fixed $W$, the Hamiltonian interaction radius $r_H$ and the Casimir readout radius $r_C$ are the smallest nonnegative integers satisfying the respective conditions
\begin{equation}
\begin{aligned}
 WHW^\dagger&=\textstyle\sum_{x=1}^L h_x, &\operatorname{supp}h_x&\subseteq B_{r_H}(x),\\
 C'_n&=WC_nW^\dagger, &\operatorname{supp}C'_n&\subseteq B_{r_C}(n).
\end{aligned}
 \label{eq:center}
\end{equation}
For $H$ we minimize over all decompositions with freely chosen centers [Fig.~\ref{fig:locality}(a)]. Each term then has diameter at most $2r_H$~\cite{Nachtergaele:2020glp}. For $C'_n$ the center is the left endpoint $n$ of its link. The largest required radius sets $r_C$ [Fig.~\ref{fig:locality}(b)].

Can another gauge or encoding keep $r_H$ bounded as $L$ grows? Unitary encoding preserves the spectral width $\Delta E=E_{\max}-E_{\min}$ and standard deviation $\sigma(H)=[\tau(H^2)-\tau(H)^2]^{1/2}$, where $\tau(X)=\traceop(X)/D$. Expand $H'=WHW^\dagger-\tau(H)\idop$ in a product of onsite operator bases orthonormal under the normalized trace and containing the identity.

Each nonidentity string in $H'$ occurs in at least one $h_x$. Assign it, with its full coefficient in $H'$, to one such $x$. Figure~\ref{fig:locality}(a) illustrates this grouping after subtracting $\tau(H)I$ from the Hamiltonian. The resulting sums $A_x$ obey $H'=\sum_x A_x$ and $\operatorname{supp}A_x\subseteq B_{r_H}(x)$. No string is assigned twice, so even overlapping groups are trace-orthogonal and $\sigma(H)^2=\sum_x\tau(A_x^\dagger A_x)$.

Suppose $d_i\le d_*$ for a constant $d_*>1$. Each window has dimension $\bar d_x=\prod_{i\in B_{r_H}(x)}d_i\le d_*^{2r_H+1}$. We bound the operator norm of $A_x$ by its Hilbert--Schmidt norm on this window and apply Cauchy--Schwarz to obtain
\begin{align}
 \frac{\Delta E}{2}
 &\le \enorm{H'}_{\rm op}\le\sum_x\enorm{A_x}_{\rm op}\nonumber\\
 &\le\sum_x\sqrt{\bar d_x\,\tau(A_x^\dagger A_x)}
 \le\sqrt{L\,d_*^{2r_H+1}}\,\sigma(H).
 \label{eq:spectral}
\end{align}
This bound places no restriction on how the strengths of individual terms scale with $L$.

To bound $\Delta E$ for $\mathrm{SU}(2)$, set $s=\lfloor L/4\rfloor$. Leave the middle region $\mathcal L_2=[s+1,L-s]$ empty. Place one fermion on each of the first and last $s$ sites and couple each group to spin $j=s/2$. For free outgoing color, take all spins up on the left and down on the right. For neutral boundaries, couple the two multiplets to a singlet. Both choices give spin $j$ across $\mathcal L_2$.

The electric energy is at least $(g^2/2)(L-2s)j(j+1)=\Theta(L^3)$ and vanishes on the empty chain. Since each hopping and mass term has bounded norm, $\enorm{H_K+H_m}_{\rm op}=O(L)$. Comparing expectations gives
\begin{equation}
 \Delta E\ge \kappa_1L^3-2\enorm{H_K+H_m}_{\rm op}\ge \kappa_2L^3
 \label{eq:DeltaE}
\end{equation}
for sufficiently large $L$, with $\kappa_1,\kappa_2>0$ independent of $L$.

For $\SUN$, couple the left end to $\SymRep^s F$ and the right to its dual using $\Lambda^{N-1}F\simeq F^*$ per site. The ends can again form a singlet. The Casimir across $\mathcal L_2$ is $(N-1)s(s+N)/(2N)$, proving Eq.~\eqref{eq:DeltaE} for both boundaries.

For free outgoing color, the normalized trace factorizes over sites. In the fourth moment of $\sum_{\ell\le n}Q_\ell^a$, tracelessness eliminates every term with an unpaired site index. The remaining terms have four equal indices or two equal pairs. These $O(n^2)$ bounded terms give $\sqrt{\tau(C_n^2)}=O(n)$ by the Hilbert--Schmidt triangle inequality at fixed $N$. Thus
\begin{align}
 \sigma(H)&\le \sqrt{\tau(H_K^2)}+\sqrt{\tau(H_m^2)}
             +\frac{g^2}{2}\sum_{n=1}^{L-1}\sqrt{\tau(C_n^2)}
             \nonumber\\
           &=O(L^2).
 \label{eq:sigma}
\end{align}
This argument allows correlations between links. For neutral boundaries, $\sqrt{\tau(C_n^2)}=O(\min\{n,L-n\})$ gives the same bound (see End Matter).

Equations~\eqref{eq:DeltaE} and~\eqref{eq:sigma} give $\Delta E/\sigma(H)=\Omega(L)$. By Eq.~\eqref{eq:spectral}, $d_*^{2r_H+1}=\Omega(L)$, so
\begin{equation}
 r_H\ge\tfrac12\log_{d_*}L-O(1).
 \label{eq:range}
\end{equation}
Equation~\eqref{eq:range} applies to every family of onto encodings with uniformly bounded register dimensions and every decomposition of $WHW^\dagger$. Within this class, the nonlocality is intrinsic and independent of gauge choice.

\topic{Nonlocality of Casimir readout}
For the Casimirs, consider the two end windows $B_{r_C}(1)$ and $B_{r_C}(L-1)$ in Eq.~\eqref{eq:center}. Since $W$ is onto, the maximally mixed physical state $\rho=\idop_{\Hphys}/D$ maps to the product state $W\rho W^\dagger=\idop_{\Kreg}/D$. If the windows were disjoint, their readouts would be independent, giving
\begin{equation}
 \covar_\tau(C'_1,C'_{L-1})=\covar_\tau(C_1,C_{L-1})=0 .
 \label{eq:Wcov}
\end{equation}
Here $\covar_\tau(A,B)=\tau(AB)-\tau(A)\tau(B)$.

For free outgoing color, write $C_{L-1}=C_1+C_{[2,L-1]}+2\sum_a Q_1^a\sum_{\ell=2}^{L-1}Q_\ell^a$. The Casimir $C_{[2,L-1]}$ on sites $2,\ldots,L-1$ is uncorrelated with $C_1$ by trace factorization. The cross term contributes zero because each $Q_\ell^a$ is traceless. As $\Fock$ contains both singlets and a fundamental multiplet,

\begin{equation}
 \covar_\tau(C_1,C_{L-1})=\vari_\tau(C_1)>0 .
 \label{eq:cov}
\end{equation}
This contradicts Eq.~\eqref{eq:Wcov}. The windows must overlap, so the distance $L-2$ between their centers cannot exceed $2r_C$. Hence
\begin{equation}
 r_C\ge\left\lceil (L-2)/2\right\rceil .
 \label{eq:rc}
\end{equation}
For neutral boundaries, the zero-flux projectors of $C_1$ and $C_{L-1}$ have positive covariance for sufficiently large $L$ (see End Matter). They inherit the Casimir support bounds. Hence Eq.~\eqref{eq:rc} holds in this regime for either boundary, regardless of register dimensions.

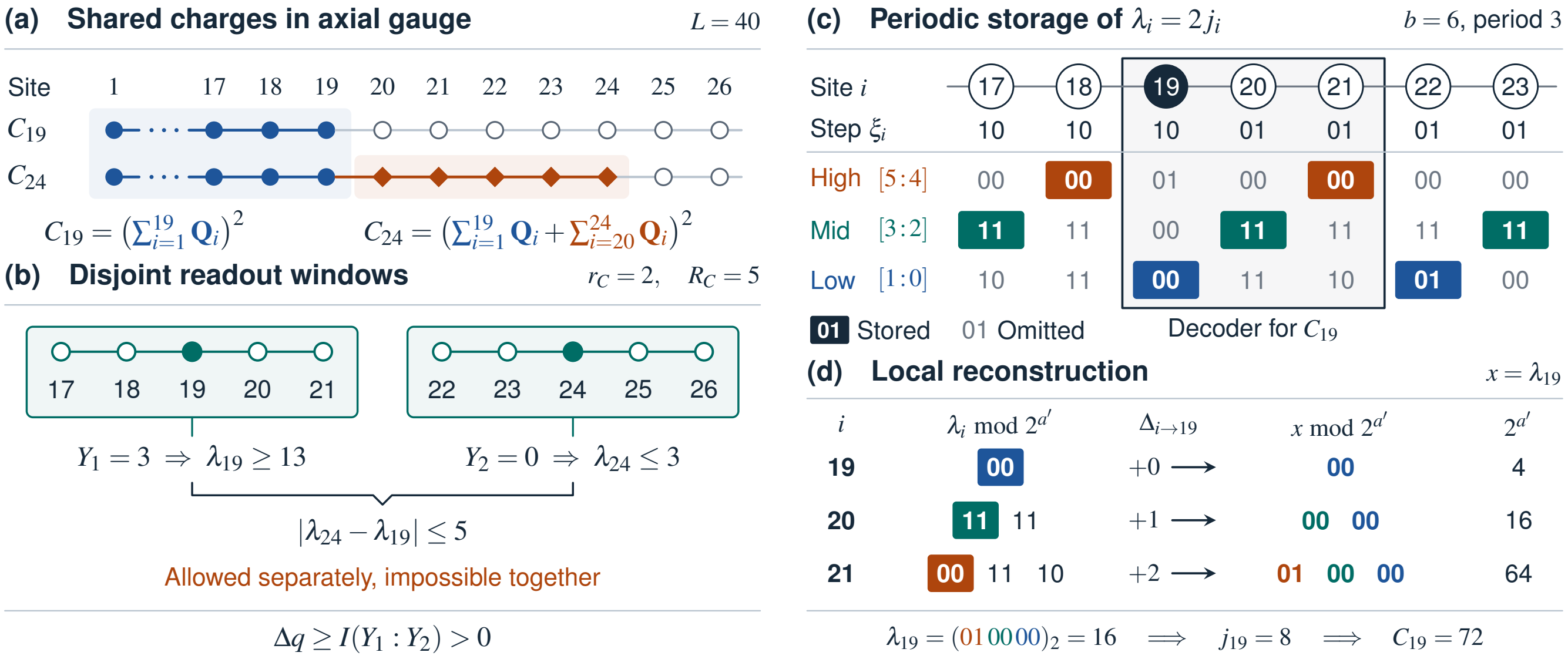
\begin{figure*}[t]
\centering
\begin{tikzpicture}[x=1pt,y=-1pt,inner sep=0pt,outer sep=0pt,
 line cap=round,line join=round,
 every node/.style={font=\fontfamily{phv}\fontsize{8}{9}\selectfont,text=miInk},
 mh/.style={font=\fontfamily{phv}\bfseries\fontsize{9}{10}\selectfont},
 ml/.style={font=\fontsize{9}{10}\selectfont}]
\path[use as bounding box] (0,0) rectangle (244,212);
\node[mh,anchor=west] at (1,6) {(a)\quad Shared charges in axial gauge};
\node[anchor=east] at (243,6) {$L=40$};
\draw[miRule,line width=.45pt] (1,15)--(243,15);
\node[anchor=west] at (2,27) {Site};
\foreach \x/\i in {36/1,68/17,86/18,104/19,122/20,140/21,158/22,176/23,194/24,212/25,230/26}
  \node at (\x,27) {$\i$};
\fill[miPrefix!7,rounded corners=2pt] (28,34) rectangle (112,63);
\fill[miExtra!8,rounded corners=2pt] (113,49) rectangle (201,63);
\foreach \y/\k in {41/19,56/24}{
 \node[ml,anchor=west] at (2,\y) {$C_{\k}$};
 \draw[miPrefix,line width=.9pt] (36,\y)--(44,\y) (60,\y)--(104,\y);
 \foreach \x in {48,52,56} \fill[miPrefix] (\x,\y) circle (.65pt);
 \foreach \x in {36,68,86,104} \fill[miPrefix] (\x,\y) circle (2.8pt);
 \draw[miRule,line width=.75pt] (194,\y)--(237,\y);
 \foreach \x in {212,230} \draw[miGray,line width=.6pt,fill=white] (\x,\y) circle (2.65pt);
}
\draw[miRule,line width=.7pt] (107,41)--(194,41);
\draw[miExtra,line width=.9pt] (107,56)--(194,56);
\foreach \x in {122,140,158,176,194}{
 \draw[miGray,line width=.6pt,fill=white] (\x,41) circle (2.65pt);
 \fill[miExtra] (\x-3.3,56)--(\x,52.7)--(\x+3.3,56)--(\x,59.3)--cycle;
}
\node[ml] at (46,73) {$C_{19}=\bigl(\textcolor{miPrefix}{\sum_{i=1}^{19}\mathbf Q_i}\bigr)^2$};
\node[ml] at (169,73) {$C_{24}=\bigl(\textcolor{miPrefix}{\sum_{i=1}^{19}\mathbf Q_i}+\textcolor{miExtra}{\sum_{i=20}^{24}\mathbf Q_i}\bigr)^2$};
\node[mh,anchor=west] at (1,88) {(b)\quad Disjoint readout windows};
\node[anchor=east] at (243,88) {$r_C=2,\quad R_C=5$};
\draw[miRule,line width=.45pt] (1,97)--(243,97);
\foreach \x/\k/\idx in {61/19/1,183/24/2}{
 \filldraw[miWindow,fill=miWindow!6,line width=.65pt,rounded corners=2pt]
     (\x-53,104) rectangle (\x+53,133);
 \draw[miWindow,line width=.75pt] (\x-42,112)--(\x+42,112);
 \foreach \p in {-2,-1,0,1,2}{
  \pgfmathtruncatemacro{\i}{\k+\p}
  \draw[miWindow,fill=white,line width=.75pt] (\x+21*\p,112) circle (2.8pt);
  \node at (\x+21*\p,124) {\i};
 }
 \fill[miWindow] (\x,112) circle (3.3pt);
 \draw[miWindow,line width=.6pt] (\x,133)--(\x,139);
}
\node[ml] at (61,146) {$Y_1=3\ \Rightarrow\ \lambda_{19}\ge13$};
\node[ml] at (183,146) {$Y_2=0\ \Rightarrow\ \lambda_{24}\le3$};
\draw[miInk,line width=.65pt] (61,154)--(61,158)--(119,158)--(122,161)--(125,158)--(183,158)--(183,154);
\node[ml] at (122,170) {$|\lambda_{24}-\lambda_{19}|\le5$};
\node[text=miExtra] at (122,185) {Allowed separately, impossible together};
\draw[miRule,line width=.45pt] (1,195)--(243,195);
\node[ml] at (122,204) {$\Delta q\ge I(Y_1:Y_2)>0$};
\end{tikzpicture}\hspace{13pt}%
\begin{tikzpicture}[x=1pt,y=-1pt,inner sep=0pt,outer sep=0pt,
     line join=round,line cap=round,
     every node/.style={font=\fontfamily{phv}\fontsize{8}{9}\selectfont,text=encInk},
     ehead/.style={font=\fontfamily{phv}\bfseries\fontsize{9}{10}\selectfont},
     edigit/.style={font=\fontfamily{phv}\bfseries\fontsize{8}{9}\selectfont},
     elabel/.style={font=\fontfamily{phv}\fontsize{8}{9}\selectfont}]
\definecolor{encInk}{RGB}{22,41,58}
\definecolor{encGray}{RGB}{109,119,131}
\definecolor{encRule}{RGB}{185,196,207}
\definecolor{encH}{RGB}{174,69,13}
\definecolor{encM}{RGB}{0,109,101}
\definecolor{encL}{RGB}{30,85,154}
\path[use as bounding box] (0,0) rectangle (244,212);
\node[ehead,anchor=west] at (1,6) {(c)\quad Periodic storage of $\lambda_i=2j_i$};
\node[anchor=east] at (243,6) {$b=6$, period $3$};
\draw[encRule,line width=.45pt] (1,15)--(243,15);
\fill[encInk!4] (102,18) rectangle (186,98);
\draw[encInk,line width=.7pt] (102,18) rectangle (186,98);
\node[anchor=west] at (2,27) {Site $i$};
\node[anchor=west] at (2,41) {Step $\xi_i$};
\draw[encRule,line width=.45pt] (1,48)--(243,48);
\foreach \yp/\level/\tag/\col in {57/High/5\!:\!4/encH,73/Mid/3\!:\!2/encM,89/Low/1\!:\!0/encL}{
 \node[elabel,anchor=west,text=\col] at (2,\yp) {\level};
 \node[elabel,anchor=east,text=\col] at (40,\yp) {$[\tag]$};
}
\draw[encGray,line width=.6pt] (46,27)--(241,27);
\foreach \site/\stepbits/\highbits/\midbits/\lowbits/\slotid [count=\pos from 0] in
 {17/10/00/11/10/M,18/10/00/11/11/H,19/10/01/00/00/L,
  20/01/00/11/11/M,21/01/00/11/10/H,22/01/00/11/01/L,23/01/00/11/00/M}{
 \pgfmathsetmacro{\xp}{60+28*\pos}
 \ifnum\site=19
   \fill[encInk] (\xp,27) circle (7.1pt);
   \node[elabel,text=white] at (\xp,27) {\site};
 \else
   \draw[encInk,fill=white,line width=.55pt] (\xp,27) circle (7.1pt);
   \node[elabel] at (\xp,27) {\site};
 \fi
 \node at (\xp,41) {\stepbits};
 \foreach \yp/\pairbits/\pairid in {57/\highbits/H,73/\midbits/M,89/\lowbits/L}{
   \ifx\slotid\pairid
     \fill[enc\pairid,rounded corners=1.2pt] (\xp-10.6,\yp-6.1) rectangle (\xp+10.6,\yp+6.1);
     \node[edigit,text=white] at (\xp,\yp) {\pairbits};
   \else
     \node[text=encGray] at (\xp,\yp) {\pairbits};
   \fi
 }
}
\fill[encInk,rounded corners=.8pt] (2,100.5) rectangle (14.5,109.5);
\node[font=\fontfamily{phv}\bfseries\fontsize{7}{8}\selectfont,text=white] at (8.25,105) {01};
\node[elabel,anchor=west] at (17,105) {Stored};
\node[elabel,text=encGray] at (55,105) {01};
\node[elabel,anchor=west] at (62,105) {Omitted};
\node[elabel] at (144,105) {Decoder for $C_{19}$};
\node[ehead,anchor=west] at (1,119) {(d)\quad Local reconstruction};
\node[anchor=east] at (243,119) {$x=\lambda_{19}$};
\draw[encRule,line width=.45pt] (1,127)--(243,127);
\foreach \xx/\lbl in {12/i,63/\lambda_i\bmod 2^{a'},117/\Delta_{i\to19},172/x\bmod 2^{a'},229/2^{a'}}{
 \node at (\xx,135) {$\lbl$};
}
\foreach \yy/\ii/\modulus/\offset/\encblock/\encnew/\done/\idx in
  {149/19/4/0/L/00/00/0,166/20/16/1/M/11/00/1,183/21/64/2/H/00/01/2}{
 \node[edigit] at (12,\yy) {\ii};
 \node at (229,\yy) {\modulus};
 \node at (109,\yy) {$+\offset$};
 \draw[encInk,->,>=stealth,line width=.7pt] (118,\yy)--(132,\yy);
 \pgfmathsetmacro{\xx}{63-8*\idx}
 \fill[enc\encblock,rounded corners=1.2pt] (\xx-7.4,\yy-6) rectangle (\xx+7.4,\yy+6);
 \node[edigit,text=white] at (\xx,\yy) {\encnew};
 \node[edigit,text=enc\encblock] at (\xx+109,\yy) {\done};
}
\node at (71,166) {11};
\node at (63,183) {11};
\node at (79,183) {10};
\node[edigit,text=encL] at (180,166) {00};
\node[edigit,text=encM] at (172,183) {00};
\node[edigit,text=encL] at (188,183) {00};
\draw[encRule,line width=.45pt] (1,195)--(243,195);
\node at (122,204) {$\lambda_{19}=(\textcolor{encH}{01}\,\textcolor{encM}{00}\,\textcolor{encL}{00})_2=16\quad\Longrightarrow\quad j_{19}=8\quad\Longrightarrow\quad C_{19}=72$};
\end{tikzpicture}
\caption{Correlated readouts and periodic storage for $\mathrm{SU}(2)$ with $L=40$ and $r_C=2$. (a) Both Casimirs include the first 19 color charges $\mathbf Q_i=(Q_i^1,Q_i^2,Q_i^3)$ (blue circles). Only $C_{24}$ includes the charges at sites 20--24 (orange diamonds). (b) The five-site windows yield the bins in Eq.~\eqref{eq:bins}, with $C_i=\lambda_i(\lambda_i+2)/4$ and $\lambda_i=2j_i$. The path in (c) gives $Y_1=3$ and the empty chain gives $Y_2=0$. Both outcomes have positive probability in the maximally mixed physical state but cannot occur together since $|\lambda_{24}-\lambda_{19}|\le5$. Thus $Y_1$ and $Y_2$ are dependent and $I(Y_1:Y_2)>0$. (c) Each bit of $\xi_i$ indicates whether a box is appended to the corresponding row of the Young diagram. High, Mid, and Low give the three bit pairs in the six-bit binary expansion of $\lambda_i=2j_i$. Site $i$ stores $\xi_i$ and only the highlighted pair, whose position repeats every three sites. (d) Reconstruction of $x=\lambda_{19}$ from the stored bits and steps at sites 19--21. Site 19 supplies the low bits $00$, giving $x\bmod 4=0$. Since $\xi_{20}=\xi_{21}=01$, we have $\lambda_{20}=x-1$ and $\lambda_{21}=x-2$. Subtracting one modulo 4 gives the low bits $11$ of $\lambda_{20}$. Combining them with its stored middle bits $11$ yields $\lambda_{20}\bmod 16=(1111)_2=15$. Adding one gives $x\bmod 16=0$. Subtracting two modulo 16 then gives the four low bits $1110$ of $\lambda_{21}$. Combining them with its stored high bits $00$ yields $\lambda_{21}=(001110)_2=14$. Finally, adding two recovers $\lambda_{19}=(010000)_2=16$, hence $j_{19}=8$ and $C_{19}=j_{19}(j_{19}+1)=72$.}
\label{fig:combined}
\end{figure*}

\topic{Locality--redundancy trade-offs}
How much extra storage restores local readout of all electric Casimirs? We now allow a larger product space $\Kreg$ and an isometry $V:\Hphys\to\Kreg$, $V^\dagger V=\idop_{\Hphys}$, with code projector $VV^\dagger$. The storage overhead in qubits is
\begin{equation}
 \Delta q=\log_2\dim\Kreg-\log_2D ,
 \label{eq:storage}
\end{equation}
up to integer rounding. For a prescribed radius $r_C$, each Hermitian representative $\widetilde C_k$ must be supported in $B_{r_C}(k)$ and satisfy $\widetilde C_kV=VC_k$. This ensures exact action without leakage from the physical subspace.

The encoded maximally mixed physical state is $\widetilde\rho=VV^\dagger/D$. Compare it with the maximally mixed product state $\rho_{\rm prod}=\idop_{\Kreg}/\dim\Kreg$ on all registers. Since $VV^\dagger\le\idop_{\Kreg}$,
\begin{equation}
 \widetilde\rho\le 2^{\Delta q}\rho_{\rm prod} .
 \label{eq:trho}
\end{equation}

Let $R_C=2r_C+1$ be the bulk window width, with $R_C=o(L)$. In $\mathcal L_2$, choose an even number $M=\Theta(L/R_C)$ of disjoint windows centered at $k_j$, with $k_{j+1}-k_j=R_C$. Writing $C_k$ also for its measured value, define the bins
\begin{equation}
 Y_j=\left\lfloor\sqrt{C_{k_j}/R_C}\right\rfloor .
 \label{eq:bins}
\end{equation}
Use the same bins for $\widetilde C_{k_j}$, assigning extra eigenvalues to bin zero since they never occur in the code. The disjoint readouts commute. Their joint distribution in $\widetilde\rho$ equals the physical distribution $p$ of $\boldsymbol Y=(Y_1,\ldots,Y_M)$. In $\rho_{\rm prod}$ it factorizes as $\pi(\boldsymbol y)=\prod_j\pi_j(y_j)$.

Equation~\eqref{eq:trho} implies $p(\boldsymbol y)\le 2^{\Delta q}\pi(\boldsymbol y)$. Averaging the log-likelihood ratio under $p$ and pairing adjacent windows [Fig.~\ref{fig:combined}(b)] gives
\begin{align}
 \Delta q&\ge D_{\rm KL}(p\Vert\pi)
 \ge \sum_{\substack{j<M\\j\ {\rm odd}}} I(Y_j:Y_{j+1})
 \nonumber\\
 &\ge \sum_{\substack{j<M\\j\ {\rm odd}}}
 \big[\mathsf H(Y_j)-\mathsf H(Y_{j+1}-Y_j)\big] .
 \label{eq:Dq}
\end{align}
Here $D_{\rm KL}$, $I$, and $\mathsf H$ denote relative entropy, mutual information, and Shannon entropy in bits. All entropies of outcomes refer to $p$, with marginals $p_j$. Factorization of $\pi$ gives $D_{\rm KL}(p\Vert\pi)=\sum_jD_{\rm KL}(p_j\Vert\pi_j)+\sum_j\mathsf H(Y_j)-\mathsf H(\boldsymbol Y)$. Dropping the nonnegative marginal terms and bounding $\mathsf H(\boldsymbol Y)$ by the sum of the pair entropies gives the second inequality. Given $Y_{j+1}$, the difference determines $Y_j$, so $\mathsf H(Y_j\mid Y_{j+1})\le\mathsf H(Y_{j+1}-Y_j)$.

The two Casimirs in Fig.~\ref{fig:combined}(a) share charges and can be correlated even in the maximally mixed physical state. In $\rho_{\rm prod}$, disjoint windows give independent outcomes. To reproduce the correlations, the encoding restricts the allowed joint states. This lowers the von Neumann entropy from $\log_2\dim\Kreg$ to $\log_2D$. Equation~\eqref{eq:Dq} shows that this entropy deficit of $\Delta q$ bits is at least the sum of the mutual informations over disjoint pairs. Each window enters this sum only once.

Each window probes a cumulative charge, but two neighboring charge sums differ only by the charge on $R_C$ sites. We bound the probability of a single bin by counting representations in a shell of highest weights. The reverse triangle inequality bounds the change in $\sqrt{C_k}$ by the magnitude of the intervening charge. For both boundaries we obtain (see End Matter)
\begin{align}
 \mathsf H(Y_j)&\ge\tfrac12\log_2(L/R_C)-O(1),\nonumber\\
 \mathsf H(Y_{j+1}-Y_j)&=O(1).
 \label{eq:entropies}
\end{align}
Summing over the $\Theta(L/R_C)$ pairs in Eq.~\eqref{eq:Dq}, we find
\begin{equation}
 \Delta q\ge c\,\frac{L}{R_C}\log_2\!\left(\frac{L}{R_C}\right)
 \label{eq:lo_deq}
\end{equation}
for a constant $c>0$. Fixed-radius readout thus costs $\Omega(L\log L)$ extra qubits.

\topic{Periodic storage}
Neighboring flux labels differ by a local step. Given these steps, we can recover a label from a few bits of each of several nearby labels.

Write $\lambda_n=\sum_{\alpha=1}^{N-1}\lambda_{n,\alpha}\varpi_\alpha$ for the highest weight after site $n$, with fundamental weights $\varpi_\alpha$ and Dynkin labels $\lambda_{n,\alpha}$. By the Pieri rule, coupling to $\Lambda^\nu F$ adds $\nu$ boxes to the Young diagram, at most one per row. Set $\xi_{n,i}=1$ if row $i$ gains a box and $0$ otherwise. Removing a full column of height $N$ leaves the Dynkin labels unchanged. Row differences give $\lambda_{n,\alpha}=\lambda_{n-1,\alpha}+\xi_{n,\alpha}-\xi_{n,\alpha+1}$ for $1\le\alpha<N$. For fixed incoming flux and occupation $\nu$, each allowed outgoing representation occurs once. The $N$ bits $\xi_n=(\xi_{n,1},\ldots,\xi_{n,N})$ specify the step and distinguish the empty and full sites even though both leave $\lambda_n$ unchanged.

A fusion basis state
$\ket{\Psi}=\ket{\xi_1,\ldots,\xi_L;\lambda_L,\mathcal M_L}$
specifies a path from $\lambda_0=0$ and a final color state $\mathcal M_L$ in $V_{\lambda_L}$. Each step changes a Dynkin label by at most one. Thus $0\le\lambda_{i,\alpha}\le i\le L$, and $b=\lceil\log_2(L+1)\rceil$ bits suffice per label component. Storing all labels gives onsite readout at a cost of $(N-1)b$ label bits per site in addition to the $N$ step bits.

For $0\le r_C<L$, split each label component into $r_C+1$ consecutive blocks of nearly equal size, numbered from zero starting at the least significant bit. If $r_C+1>b$, some blocks are empty. At site $i$, store block $(i-1)\bmod(r_C+1)$ of each component of $\lambda_i$, collectively $\mathrm{slot}_i(\lambda_i)$. This gives
\begin{equation}
 V^{(r_C)}\ket{\Psi}=\ket{\lambda_L,\mathcal M_L}\otimes
 \bigotimes_{i=1}^L\ket{\xi_i,\mathrm{slot}_i(\lambda_i)} .
 \label{eq:encodew}
\end{equation}

Retaining all steps and the final color state makes this map isometric. Any $r_C+1$ consecutive sites containing $n$ lie in $B_{r_C}(n)$ and supply every block position once. The blocks come from different labels. For $i\le n$, local steps give the offsets
\begin{equation}
 \Delta_{i\to n,\alpha}=\lambda_{n,\alpha}-\lambda_{i,\alpha}
 =\sum_{\ell=i+1}^{n}(\xi_{\ell,\alpha}-\xi_{\ell,\alpha+1}) .
\end{equation}

For $i>n$, reverse the sign of $\Delta_{n\to i,\alpha}$. Recover the bits from low to high, accounting for carries (see End Matter). See Fig.~\ref{fig:combined}(c) and (d) for $C_{19}$.

Each full period stores $(N-1)b$ label bits in total, at most $(N-1)\lceil b/(r_C+1)\rceil$ per site. There are at most $(L+1)^{N-1}$ final weights, each of polynomial dimension by Weyl's formula. Thus the final register uses $O(\log L)$ bits distributed among the sites. For either boundary,
\begin{equation}
 \Delta q\le (N-1)\left\lceil\frac{L}{r_C+1}\right\rceil b+O(\log L).
 \label{eq:upper}
\end{equation}
For neutral boundaries the same map restricts to $\Hzero$, and $NL-\log_2\dim\Hzero=O(\log L)$ (see End Matter). Equations~\eqref{eq:lo_deq} and~\eqref{eq:upper} match in order when $\log(L/R_C)=\Theta(\log L)$, including $r_C=\Theta(L^\beta)$ for fixed $0\le\beta<1$.

Conversely, how local can Casimir readout be if only a constant number of ancillary qubits is available per site? Suppose $\Delta q=O(L)$. For $R_C\le\sqrt L$, Eq.~\eqref{eq:lo_deq} gives $R_C\Delta q\ge(c/2)L\log_2 L$, so $r_C=\Omega(\log L)$. Larger windows already satisfy this bound. Conversely, at $r_C=\Theta(\log L)$ the encoding in Eq.~\eqref{eq:encodew} stores only $O(1)$ extra bits per site. Thus the logarithmic readout radius is optimal.

\topic{Summary}
In this Letter, we have established two locality no-go theorems for redundancy-free encodings of $(1+1)$-dimensional $\SUN$ lattice gauge theories with staggered fermions in the Kogut--Susskind Hamiltonian formulation. Even with free outgoing color, where the physical Hilbert space factorizes exactly over sites, the full Hamiltonian requires an interaction radius $r_H=\Omega(\log L)$ for bounded register dimensions, while the readout of electric Casimirs requires a radius $r_C=\Omega(L)$ irrespective of register dimensions. We have further investigated the minimum number of ancillary qubits required to restore local Casimir readout. By deriving a lower bound on the storage overhead and constructing an explicit periodic encoding, we have quantified the trade-off between locality and redundancy. In particular, fixed-radius readout requires $\Theta(L\log L)$ ancillary qubits in total, whereas a constant overhead per site suffices to achieve the optimal readout radius $\Theta(\log L)$.

\topic{Acknowledgments} 
We thank Xingyu Guo, Tetsuo Hatsuda, Duc Truyen Le, Yan Lyu, Xiaolin Wang, Xiaoyang Wang, Zhe Wang, and Hongxi Xing for insightful discussions. This work is supported by the RIKEN TRIP initiative (RIKEN Quantum).

\topic{AI Use Disclosure}
The author conceived the research problem and formulated the research questions. The mathematical proofs presented in this Letter were developed by ChatGPT 6.2 Sol and ChatGPT 6.3 Astra (OpenAI) under the author's direction. The author independently verified all mathematical derivations and proofs. The original manuscript was written by the author and subsequently polished with the assistance of Gemini Neon (Google) and ChatGPT 6.3 Astra (OpenAI). Figures~\ref{fig:locality} and~\ref{fig:combined} were generated by ChatGPT 6.3 Astra (OpenAI) under the author's guidance. The author takes full responsibility for the scientific content, accuracy, and integrity of
this work.

\ifapslayout\else\clearpage\fi
\ifapslayout\else
  \bibliographystyle{unsrtnat}
\fi
\bibliography{refs}

\par\medskip
\centerline{\textbf{End Matter}}
\smallskip

\topic{Representation weights in the physical trace}
Write $\Fock^{\otimes j}=\bigoplus_\lambda
\mathbb C^{m_j(\lambda)}\otimes V_\lambda$, where the irreducible representation $V_\lambda$ has highest weight $\lambda$, dimension $d_\lambda$, and multiplicity $m_j(\lambda)$. Set $D_j=m_j(0)$, the dimension of the singlet sector on $j$ sites. For $G=\SUN$, write $h=N^2-1$ and let $dU$ denote normalized Haar measure. Below, $c$ denotes positive constants depending only on $N$. The onsite character $\chi(U)=\det(1+U)$ is real because $\det U=1$. Its absolute value takes its unique maximum $d$ at the identity. In local coordinates, for traceless Hermitian $X$,
\begin{equation}
 \chi(e^{iX})/d=1-\tfrac18\traceop_F X^2+O(\enorm{X}^4).
\end{equation}
Gaussian bounds near the identity give
\begin{align}
 D_j&=\int_G\chi(U)^j\,dU=\Theta(d^j j^{-h/2}),\nonumber\\
 m_j(\lambda)&=\int_G\overline{\chi_\lambda(U)}\,\chi(U)^j\,dU
 \le c\,d_\lambda d^j j^{-h/2}.
 \label{eq:haar}
\end{align}
Here $j\ge1$, $\chi_\lambda$ is the character of $V_\lambda$, and $|\chi_\lambda|\le d_\lambda$. Outside a fixed neighborhood of the identity, $|\chi|$ has an upper bound strictly less than $d$. The contribution from that region is exponentially suppressed, so the lower bound on $D_j$ also holds for odd $j$. In particular, $NL-\log_2 D_L=O(\log L)$.

For a block of $\ell$ sites, the probabilities of representation $\lambda$ under the two normalized traces are
\begin{align}
 P_{\rm out}(\lambda)&=m_\ell(\lambda)d_\lambda/d^\ell,\nonumber\\
 P_0(\lambda)&=m_\ell(\lambda)m_{L-\ell}(\lambda^*)/D_L .
 \label{eq:probs}
\end{align}
The second formula follows because $V_\lambda\otimes V_\mu$ contains one singlet for $\mu=\lambda^*$ and none otherwise. For $\ell\le L/2$, Eq.~\eqref{eq:haar} gives $P_0(\lambda)\le c P_{\rm out}(\lambda)$. Thus the product-trace bounds on the first and second moments of the block Casimir, $O(\ell)$ and $O(\ell^2)$, hold also in the singlet trace. For a larger block in a singlet, its complement has the same Casimir. This proves the estimate used in Eq.~\eqref{eq:sigma}.

\topic{Variance for free outgoing color}
On one site the normalized trace satisfies $\tau(Q^a Q^b)=\delta^{ab}/8$, as follows from $\tau(\phi_{n,i}^\dagger\phi_{n,j})=\delta_{ij}/2$ and the fermion anticommutation relations in the maximally mixed state. Expand $C_j$ into onsite Casimirs and the pair terms $2\sum_aQ_x^a Q_y^a$ with $x<y$. Different pairs are uncorrelated because at least one site carries a single traceless charge. The same argument removes cross terms between onsite and pair contributions. Hence
\begin{equation}
 \vari_\tau(C_j)=j\,\vari_\tau(C_1)+
 \frac{N^2-1}{16}\binom{j}{2}.
 \label{eq:fluxvar}
\end{equation}
Splitting the charges at any $j\le k$ as in the proof of Eq.~\eqref{eq:cov} gives $\covar_\tau(C_j,C_k)=\vari_\tau(C_j)$ by the same trace factorization. Thus the variance of the sum of the interior $C_j$ is $\sum_{j=1}^{L-1}[1+2(L-1-j)]\vari_\tau(C_j)=\Theta(L^4)$. Since $\sigma(H_K+H_m)=O(L)$, the reverse triangle inequality for the centered Hilbert--Schmidt norm gives $\sigma(H)=\Theta(L^2)$.

\topic{Endpoint correlations for neutral boundaries}
Let $P_1$ and $P_{L-1}$ project onto zero flux at links $1$ and $L-1$. On $\Hzero$ these are the singlet projectors on the first and last matter sites. Each site has two singlets, so
\begin{equation}
 \covar_\tau(P_1,P_{L-1})=4\,\frac{D_LD_{L-2}-D_{L-1}^2}{D_L^2}.
 \label{eq:neutral}
\end{equation}
With $u=\chi(U)$ and $v=\chi(U')$, the difference $D_LD_{L-2}-D_{L-1}^2$ equals
\begin{equation}
 \frac12\int_{G\times G}(uv)^{L-2}(u-v)^2\,dU\,dU' .
\end{equation}
Choose $a<d$ with $|\chi|\le a$ wherever $\chi\le0$. The absolute contribution from $uv<0$ is $O((ad)^{L-2})$. For any $\sqrt{ad}<b_0<d$, there are two open sets near the identity on which $\chi>b_0$ and whose character ranges are separated by a positive gap. Their product contributes at least $c(b_0^2)^{L-2}$ for some $c>0$. Hence Eq.~\eqref{eq:neutral} is positive for all sufficiently large $L$, irrespective of parity.

\topic{Entropy of the coarse flux}
At a cut $k=k_j$ in the middle region, both $k$ and $L-k$ are $\Theta(L)$. Thus Eqs.~\eqref{eq:haar} and \eqref{eq:probs} bound the probability of any $\lambda$ by $c L^{-h/2}d_\lambda^2$ for either boundary. Normalize long roots to have squared length two and denote the Weyl vector by $\rho_{\rm W}$. Then
\begin{equation}
 c_2(\lambda)=
 \tfrac12\big(\enorm{\lambda+\rho_{\rm W}}^2-\enorm{\rho_{\rm W}}^2\big).
 \label{eq:weyl}
\end{equation}
Write $p_j(y)=\Pr(Y_j=y)$. A bin $R_C y^2\le c_2(\lambda)<R_C(y+1)^2$ selects $\mathcal R_y\le\enorm{\lambda+\rho_{\rm W}}<\mathcal R_{y+1}$, where $\mathcal R_y^2=2R_Cy^2+\enorm{\rho_{\rm W}}^2$. The shell has width $O(\sqrt{R_C})$ and outer radius $O(u_y)$ with $u_y=1+\sqrt{R_C}\,(y+1)$. Thickening by the diameter of a fixed weight-lattice cell bounds the number of weights by $c\sqrt{R_C}\,u_y^{N-2}$ in rank $N-1$. Weyl's dimension formula gives $d_\lambda\le c u_y^{N(N-1)/2}$. Summing yields
\begin{equation}
 p_j(y)\le c\sqrt{\frac{R_C}{L}}\,
 \left[1+\sqrt{\frac{R_C}{L}}(y+1)\right]^{h-1}.
 \label{eq:shell}
\end{equation}
Since $Y_j\le\sqrt{C_{k_j}/R_C}$ and $\EE C_{k_j}=O(L)$, the mean of the bracket is bounded independently of $L$ and $R_C$. Averaging $-\log_2 p_j(Y_j)$ and applying Jensen's inequality to the logarithm proves the first bound in Eq.~\eqref{eq:entropies}.

Let $A$ be the prefix ending at $k_j$ and $B'$ the next $R_C$ sites. Write $Q_A^a=\sum_{i\in A}Q_i^a$ and similarly for other blocks. The Casimirs of $A$, $B'$, and $A\cup B'$ commute. Individual charges need not preserve the singlet space, so we work in $\bigoplus_a\Fock^{\otimes L}$. For a normalized joint eigenvector $\psi$, the vectors $(Q^a_A\psi)_a$ and $(Q^a_{A\cup B'}\psi)_a$ have norms $\sqrt{C_A}$ and $\sqrt{C_{A\cup B'}}$, using the corresponding eigenvalues. Their difference has norm $\sqrt{C_{B'}}$. The reverse triangle inequality and rounding give
\begin{equation}
 |Y_{j+1}-Y_j|\le 1+\sqrt{C_{B'}/R_C}.
\end{equation}
The block estimate $\EE C_{B'}=O(R_C)$ bounds the second moment of the integer increment uniformly. For $\delta Y_j=Y_{j+1}-Y_j$, comparison with the law proportional to $2^{-z^2}$ on $\mathbb Z$ gives $\mathsf H(\delta Y_j)\le\EE (\delta Y_j)^2+\log_2\sum_{z\in\mathbb Z}2^{-z^2}$ by nonnegativity of relative entropy. This proves Eq.~\eqref{eq:entropies}.

\ifapslayout\else\clearpage\fi
\topic{Reconstruction and hopping}
Block $t$ contains bits $[a,a')$, where $a=\lfloor tb/(r_C+1)\rfloor$ and $a'=\lfloor(t+1)b/(r_C+1)\rfloor$. Within a period containing $n$, let $z$ be block $t$ of $\lambda_{i,\alpha}$ stored at site $i$. For $x=\lambda_{n,\alpha}$ and $\Delta=\Delta_{i\to n,\alpha}=x-\lambda_{i,\alpha}$, subtract $\Delta$ from the known low bits of $x$, insert $z$, and add $\Delta$ back to obtain
\begin{equation}
 x\bmod 2^{a'}=
 \big[((x-\Delta)\bmod 2^a)+2^a z+\Delta\big]\bmod 2^{a'} .
 \label{eq:decode}
\end{equation}
Starting from $x\bmod 1=0$, the recursion recovers all $b$ bits, skipping empty blocks ($a'=a$). Evaluating $c_2(\lambda_n)$ on the decoded labels gives a diagonal local representative, set to zero on locally invalid patterns.

In Fig.~\ref{fig:combined}(d), $x=\lambda_{19}$ and the steps $\xi_{20}=\xi_{21}=01$ give $\lambda_{20}=x-1$ and $\lambda_{21}=x-2$. Site 19 supplies $x\bmod4=0$. At site 20, subtracting one modulo four gives the low pair $11$. Appending the stored middle pair gives $(11\,11)_2=15$. Adding one yields $x\bmod16=0$. At site 21 the low four bits represent $14$. Inserting $00$ and adding two gives $x=16$.

The mass term depends only on the onsite occupation $\sum_{i=1}^N\xi_{n,i}$. Fix a common Clebsch--Gordan convention for each incoming representation. In site order, the even hopping operator on $(n,n+1)$ acts only on those two sites. It preserves the earlier path and commutes with color on $V_{\lambda_{n-1}}\otimes\Fock\otimes\Fock$. By Schur's lemma it acts on the two-step multiplicity space as a matrix tensored with the identity on $V_{\lambda_{n+1}}$, leaving all later steps unchanged.

For $r_C\ge1$, choose $r_C+1$ consecutive sites containing the bond. Equation~\eqref{eq:decode} recovers $\lambda_n$, and the two steps give both adjacent labels. For $r_C=0$ the two sites store their labels in full. At fixed adjacent labels and spectator data, the two steps determine the intermediate label and hence its stored block. Allowed two-step paths therefore correspond bijectively to locally consistent patterns. Changing the two-step path at fixed endpoints leaves every exterior label and step unchanged. The same hopping matrix works for every exterior completion. Update the two steps and the stored block of $\lambda_n$, extending by zero on locally inconsistent patterns.

Center each term on a site nearest the midpoint of its window. With $V=V^{(r_C)}$ this gives $\widetilde H V=VH$ with interaction radius at most $\max\{1,\lceil r_C/2\rceil\}$ using the extra registers of Eq.~\eqref{eq:encodew}.

\end{document}